\documentclass[runningheads]{llncs}
\usepackage[T1]{fontenc}
\usepackage{xltabular} 
\usepackage{booktabs}  
\usepackage{ragged2e}  
\usepackage{tikz}
\usepackage{amsmath}
\usepackage{multirow}
\usepackage{booktabs}
\usepackage{filecontents}
\usepackage{subcaption}
\usepackage{soul}
\usepackage[linesnumbered,ruled,vlined]{algorithm2e}
\usepackage{comment}
\usepackage[table]{xcolor}
\usepackage{verbatim}
\begin{document}
\title{Orchestrated Chaos: Transforming Stochastic Race Conditions into Deterministic Exploits}
%
%
\author{Efstratios Chatzoglou\inst{1} \and
Vyron Kampourakis \inst{2} 
 \and
Georgios Kambourakis \inst{1} \and
Angelos Stavrou \inst{3}}

\authorrunning{E. Chatzoglou et al.}
%
\institute{University of the Aegean, Karlovasi, Greece \email{\{efchatzoglou, gkamb\}@aegean.gr} \and Norwegian University of Science
and Technology, Gjøvik, Norway \email{vyron.kampourakis@ntnu.no} \and Virginia Tech, Arlington, VA, USA \email{angelos@vt.edu}}
%
%
%
\maketitle              
\begin{abstract}
Race\footnote{This work has been submitted to the IEEE for possible publication. Copyright may be transferred without notice, after which this version may no longer be accessible.} conditions are traditionally viewed as unreliable, stochastic vulnerabilities limited by network jitter and protocol state. In this paper, we demonstrate how race conditions in HTTP/3 and extensible priorities in RFC 9218 can become near-deterministic server-side vulnerabilities. To that end, we introduce two novel attack classes: Temporal Hijacking (TH) and Server-Side Race Orchestration (SSRO), comprising a total of nine variants that achieve timing control via the protocol's internal state, reducing dependence on network synchronization. A remote attacker, without any permissions and using standard client-side protocols, can weaponize Time-of-Check to Time-of-Use (TOCTOU) vulnerabilities to violate critical business logic. This includes altering the protocol's FIFO state to enable the concurrent execution of mutually exclusive ``Purchase-and-Cancel'' actions. Our approach exposes a critical architectural composition flaw: where Single-Packet Attacks (SPA) fail, our methods consistently trigger over 16x the permitted transactions in typical N-tier, real-world deployments. Leveraging payload-induced latency (JSON padding) further increased success rates by 20x. Moreover, evaluating different backend databases revealed a 67\% variance in resilience. A large-scale analysis of 10,000 domains shows that 87\% of top-ranking web infrastructure is susceptible to priority-based orchestration attacks. Our findings have been reported to CERT via a coordinated disclosure process, and our open-source identification tool, TimeOrch, is publicly available at \url{https://github.com/efchatz/timeorch}.

\end{abstract}
\section{Introduction}
\label{S:Introduction}

The transition from HTTP/1.1 to HTTP/3 (H3) has been motivated by the pursuit of lower latency and the elimination of Head-of-Line (HoL) blocking. The QUIC protocol (RFC 9000) is increasingly adopted in both web and IoT environments~\cite{Almeida2025}. The newly introduced performance-oriented features, such as deep multiplexing, stream prioritization (RFC 9218), and QPACK field compression (RFC 9204), introduce high-precision synchronization primitives. Our research establishes that these primitives, alongside modern extensible priorities, transform race condition exploitation from a stochastic network challenge into deterministic server-side orchestration vulnerabilities. Critically, an attacker can achieve remote exploitation using standard, unprivileged, and unmodified client-side software running on commodity hardware. Thus, by manipulating protocol-level state alone, an adversary can weaponize Time-of-Check to Time-of-Use (TOCTOU) vulnerabilities to violate critical business logic. This leads to unauthorized double-spending, quota circumvention, simultaneous execution of mutually exclusive ``Purchase-and-Cancel'' actions, or high-privilege account takeovers, among other issues.

To demonstrate these attacks\footnote{Preliminary practical aspects of the attacks studied in this work were presented at Black Hat USA 2026 (Briefings). This article provides the complete attack analysis, comprehensive experimental evaluation, and mitigation insights.}, we measured their efficacy against different multi-tier web architectures reflecting typical real-world deployments. Our findings reveal a critical architectural compositional flaw introduced by the strict timing requirements introduced in H3. While Single-Packet Attacks (SPA)~\cite{kettle2023-singlepacket} frequently fail against modern stacks (e.g., PostgreSQL with .NET or LiteSpeed PHP), our new threat vectors consistently trigger over 16 times the permitted transactions with near-deterministic success. Furthermore, leveraging payload-induced latency (JSON padding), we boost the exploit success rate twenty-fold (20x) when compared to vanilla requests. Our results confirm that our padding technique effectively weaponizes high-performance asynchronous pipelines. For instance, Go's goroutine-based concurrency makes it 10 times more vulnerable to state-check bypasses regardless of the transport protocol version. To make matters worse, unlike SPAs, which are physically constrained by Path MTU and proxy buffering, we can weaponize protocol logic to ``freeze'' requests in server memory. This ensures effectiveness even under strict mitigations, such as restrictive \texttt{MAX\_CONCURRENT\_STREAMS} settings, by utilizing cross-protocol and protocol-state attack orchestration. 

We distill our findings into two novel attack classes comprising a total of nine distinct variants. The Temporal Hijacking (TH) class (4 variants) targets the assumed First-In-First-Out (FIFO) execution order of backends. To achieve that, we exploit legacy H2 dependency trees (RFC 7540) and modern H3 extensible priorities (RFC 9218) to invert or align backend execution with microsecond precision. Another attack class called Server-Side Race Orchestration (SSRO) (5 variants) utilizes H3-specific mechanisms. These comprise QPACK (RFC 9204) blocked streams, dynamic table capacity saturation, and cross-protocol synchronization to create server-state resident synchronization gates. By intentionally triggering protocol-state dependencies, the attacker compels the server to buffer a batch of requests internally, only releasing them to the backend as a perfectly synchronized burst. The attack takes place once a specific ``trigger'' instruction is transmitted. This architectural failure persists across the entire stack, from the Load Balancer's (LB) flow control to the database's (DB) isolation level.

Our extensive experiments confirm that in the H3 era, edge layering has introduced complexity, transitioning it from an isolation boundary to an unwitting accomplice that can lead to state corruption. Indeed, among others, our large-scale evaluation of the top 10k domains revealed that 87\% of modern web infrastructure is susceptible to priority-based orchestration. While 70\% of these sites still rely on legacy HTTP/2 (H2) dependency-based prioritization (RFC 7540), the vulnerability remains protocol-agnostic. Crucially, this susceptibility manifests as ``inverted execution'': by assigning higher priority to a second, later request, an attacker can force the backend to process it before a preceding low-priority request has finalized its state transition (i.e., its backend database state update, such as balance deduction or status flag mutation). This paradoxically turns standard-compliant prioritization~\textendash~meant to improve performance~\textendash~into a precision tool for reordering backend transactions and bypassing state-check atomicity. Furthermore, approximately 20\% of these sites support advanced QPACK configurations. This includes large dynamic tables and high stream-blocking limits, which provide the necessary primitives for even more sophisticated server-side synchronization. In accordance with responsible disclosure, we have reported these architectural vulnerabilities to CERT (VU\#940968) through the Coordinated Vulnerability Disclosure (CVD) process.

The rest of this paper is organized as follows: Section~\ref{S:Related Work} provides the research context and situates our work within the existing literature, followed by the adversary definition in \S~\ref{S:Threat Model}. Sections~\ref{S:Experimental Setup} and~\ref{S:Methodology} detail our testbed and the nine attack variations introduced in this study. Section~\ref{S:Results} presents our empirical and real-world findings, while \S~\ref{S:Countermeasures} discusses potential mitigations. Finally, \S~\ref{S:Conclusions} summarizes our work and future perspectives.

\section{Related Work}
\label{S:Related Work}

Web security research covers a broad spectrum, ranging from classical SQL injection~\cite{kumar2024analysis} and session hijacking~\cite{muzammil2024unveiling} to comprehensive analytical surveys of evolving cyber threats and defense mechanisms~\cite{almelehy2025analytical}. Within this landscape, specialized threats involving microservices~\cite{jayalath2024microservice} and advanced automated vulnerability discovery via state-aware fuzzing~\cite{guler2024atropos} highlight the increasing complexity of modern systems. Race conditions stand out because they remain notoriously difficult to exploit persistently and equally hard to detect. Recent studies have investigated the diverse factors, such as network latency and server load, that influence the success of these exploits~\cite{LOI2026}, while other work has specifically identified race condition vulnerabilities within the widespread ecosystem of WordPress plug-ins~\cite{miyachi2024race}. Furthermore, vulnerabilities in DB engines~\cite{chen2025racedb} underscore the depth of the problem.

The primary challenge in remote timing exploitation, specifically, is the suppression of network-induced jitter. Van Goethem et al.~\cite{vangoethem2020timeless} demonstrated that concurrency and packet coalescing can remove network noise by focusing on relative execution order. This foundation enabled the SPA~\cite{kettle2023-smashing}, which squeezes multiple requests into a sub-1ms window, while subsequent work by Van der Linden et al.~\cite{vanderlinden2023time} improved these attacks by synchronizing with server-side clocks via HTTP response metadata.

The broader H2 security landscape has focused heavily on binary framing and multiplexing~\cite{rfc9113}. Kettle established that withholding final fragments can force simultaneous server-side processing~\cite{kettle2023-singlepacket}, while other research has explored request smuggling via proxy downgrades and parser differentials. For example, \texttt{FRAMESHIFTER} demonstrated how H2-to-HTTP/1 conversion allows for frame-sequence manipulation~\cite{jabiyev2022-frameshifter}, and T-Reqs utilized differential fuzzing to identify inconsistent request boundary interpretations~\cite{jabiyev2021-treqs}.

Recent studies have transitioned these concepts to H3 and QUIC~\cite{rfc9114,rfc9000,LOI2026,NasiriCK26}. While the SPA concept applies to H3 via UDP datagram packing, it remains physically constrained by path MTU limits~\cite{kettle2023-singlepacket}. Experimental analysis of QUIC pacing reveals that user-space implementations exhibit substantial burstiness and scheduling jitter~\textendash~stemming from kernel interactions and offloading mechanisms~\textendash~which limits the reliability of transport-layer synchronization~\cite{kempf2025-quicsteps}. These limitations are compounded by the fact that HTTP/3's stream multiplexing and prioritization often fail to achieve effective concurrency, as loss and scheduling effects frequently reintroduce HoL blocking and stall practical progress~\cite{sander2022-http3hol}. Beyond timing, protocol-level abuses such as the Rapid Reset (CVE-2023-44487) exploit stream cancellation to drive DoS~\cite{cve2023-44487}, while QUICforge has identified amplification and request-forgery vectors unique to the QUIC handshake and anti-amplification limits~\cite{gbur2023-quicforge}. Further research has highlighted how HTTP/3 architectural nuances can lead to significant network service disruptions~\cite{selvam2024security}. Comprehensive surveys continue to catalog this evolving landscape, providing taxonomies of QUIC-specific vulnerabilities, threats, and emerging attack vectors~\cite{chatzoglou2022-quicattacks,chatzoglou2023-http3dataset,Joarder2024}.

Our research complements these protocol-level analyses by addressing the specific architectural limitations of SPAs. While legacy SPAs utilize H2/H3 multiplexing, they often fail against specific backend stacks (e.g., .NET with PostgreSQL) due to narrow exploitation windows~\cite{kettle2023-singlepacket}. This failure persists even when coalescing request fragments into a single TCP segment or UDP datagram~\cite{kettle2023-singlepacket,kettle2023-smashing}. For instance, in environments utilizing PostgreSQL with .NET or LSPHP, SPA methods frequently fail to exploit limit-overrun vulnerabilities, e.g., multiple coupon applications. This failure stems from the narrow exploitation window created by how PostgreSQL handles these backend applications. Our approach overcomes these constraints by eliminating backend jitter; by holding requests in LB memory and releasing them simultaneously, we achieve an $\approx$99\% success rate in scenarios where SPAs achieve 0\%, such as synchronized ``Purchase-and-Cancel'' actions. Furthermore, our novel synchronization primitives ensure deterministic release, rendering the attack immune to stochastic delays introduced by proxy buffering.

Our method also bypasses common infrastructure mitigations. SPAs are neutralized when \texttt{SETTINGS\_MAX\_CONCURRENT\_STREAMS parameter} is set to 1; however, our use of cross-protocol and protocol-state orchestration remains effective. Additionally, we address strict JSON parsing constraints; while SPA success rates can drop to zero when targeting stacks with rigorous JSON body analysis, our JSON padding variations increase success rates by 30–40\% over standard approaches.

\section{Threat model}
\label{S:Threat Model}



This work assumes a remote, unprivileged attacker interacting with the target service via the public internet using standard, legacy hardware and commodity network access, e.g., residential connections or basic Virtual Private Server (VPS). We demonstrate that the vulnerability stems from protocol design, requiring no modifications to the underlying protocol stack, OS kernels, or networking hardware. Positioned outside the target's administrative boundary, the adversary has no internal network access, codebase visibility, or on-path capabilities to intercept third-party traffic. From a black-box perspective, they manage the application-layer lifecycle using standard client-side tools to manipulate HTTPS connections, methods, headers, and payloads. Instead of intercepting packets, the attacker leverages architectural features of H2 and H3~\textendash~specifically stream prioritization and QPACK~\textendash~to transform the server into a synchronization primitive for deterministic remote exploits.

\section{Environment and testbed configuration}
\label{S:Experimental Setup}





To replicate production web environments, we utilize a multi-tier testbed mirroring common real-life distributed N-tier microservices patterns. Each experiment runs as a chained service path across distinct hosts to eliminate co-residency artifacts like CPU cache side-channels. The topology follows a structured path: LB $\rightarrow$ Web Server $\rightarrow$ Backend application $\rightarrow$ Redis (scenario-dependent as given in \S~\ref{SS:App:Scenarios}) $\rightarrow$ Relational DB. Importantly, comparative testing confirms results remain consistent even when reversing the LB and Web Server order, proving vulnerabilities are protocol-inherent rather than topology-specific. The evaluation employs a diverse array of industry-standard, stable software releases to represent modern infrastructure:



\begin{itemize}

\item \textbf{LBs}: NGINX v1.28.0, HAProxy v3.2.8-1ppa1\textasciitilde noble, and Envoy v1.36.2.
\item \textbf{Web servers}: Caddy v2.10.2, OpenLiteSpeed v1.8.5, Kestrel (front-end for ASP.NET), NGINX v1.28.0, and Gunicorn v23.0.0/Uvicorn v0.38.0.
\item \textbf{Backend application stacks}: .NET v8.0.21, Spring v21.0.9, Go v1.22.2, FastAPI v0.121.3, and LiteSpeed PHP (LSPHP) v8.3.
\item \textbf{Data layer} (cache and DBs): Redis v8.4.0 (cache), MySQL v8.4.7 (relational), and PostgreSQL v18.1 (relational).
\item \textbf{Environment and tools}: Ubuntu 22.04, H2SpaceX~\cite{h2spacex}, H3SpaceX~\cite{h3spacex}, Python v3.10.12, Go v1.24.5, aioquic v1.3.0, and pylsqpack v0.3.23.

\end{itemize}

\section{Methodology}
\label{S:Methodology}


This section outlines the methodology employed to assess the security implications of advanced HTTP features. We categorize exploits into TH (using stream prioritization to manipulate execution order) and SSRO (using primitives like QPACK blocking for internal synchronization). These attacks are evaluated against four application scenarios detailed in \S~\ref{SS:App:Scenarios} using diverse request encodings and quantitative indicators to measure precision and reliability from an attacker's viewpoint. To facilitate reproducibility and independent verification, Sections \S~\ref{A:algos} and \S~\ref{A:Attack:Flows} of the Appendix provide pseudocode and an indicative partial HTTP/3 attack flow for several attack variations.

\subsection{Temporal Hijacking}
\label{SS:Temporal:Hijacking}

An attacker can exploit the absence of HoL blocking in H3 to escalate request-reordering attacks. Because H3 allows streams to be processed independently, an attacker can manipulate their processing order within the backend application, bypassing intended FIFO logic. Table~\ref{T:TemporalHijacking:SSRO} in Appendix \S~\ref{A:Summarization:Tables} summarizes the attack variations (v) described in this section.

\noindent \textbf{V1 (Proxy buffering):} An attacker transmits parallel requests but ``holds'' one by transmitting only its headers, controlling when the proxy forwards the full request to the backend.

\noindent \textbf{V2 (Priority-based reordering):} The second variation utilizes RFC 9218 (Extensible Priorities). Under this standard, a server should prioritize requests based on the priority header, specifically the urgency parameter (\texttt{u}), ranging from 0 (highest) to 7 (lowest). An attacker can transmit a ``Purchase'' order followed by a ``Cancel'' order, assigning \texttt{u=7} to the former and \texttt{u=0} to the latter. If the server respects RFC 9218, it will prioritize the second request, leading to race conditions or parallel execution vulnerabilities. Algorithm~\ref{Algo:Priority} in Appendix \S~\ref{A:algos} illustrates the step-by-step logic used to carry out this attack variation.

\noindent \textbf{V3 (Priority update):} Involves the \texttt{PRIORITY\_UPDATE} frame (RFC 9218, \S7) to dynamically elevate a specific request's priority mid-stream.

\noindent \textbf{V4 (Dependency tree):} This leverages the \texttt{dependency weights HEADERS frame} (RFC 7540, \S5.3)~\textendash~a feature that remains supported in H2~\textendash~to manipulate the server's internal request scheduling. Although many modern implementations are transitioning toward RFC 9218, the legacy dependency-weight system remains a viable vector for TH. Exploitation is significantly more reliable when parameters are header-resident because headers are processed as atomic metadata, allowing the server's scheduler to act on priority instructions immediately during the parsing phase. This allows the high-priority request to be dispatched to the backend worker with near-instantaneous precision. Conversely, body-resident parameters introduce application-layer jitter during parsing (e.g., JSON reassembly), which can negate the synchronization. Notably, the findings of \S~\ref{SS:Real:World:Evaluation} indicate that most production servers ($\approx$70\%) have not fully transitioned to RFC 9218 for H2 and still rely on the older, more complex RFC 7540 implementation.

\subsection{Server-Side Race Orchestration}
\label{SS:SSRO}

SSRO represents an efficiency improvement over traditional network-timing attacks such as the SPA~\cite{kettle2023-singlepacket}. While traditional race conditions rely on precise network timing, SSRO attacks leverage protocol-level features to synchronize request execution internally on the server. Table~\ref{T:TemporalHijacking:SSRO} in Appendix \S~\ref{A:Summarization:Tables} summarizes the five SSRO variations identified in this work.

\noindent \textbf{V1 (QPACK blocked streams):} Exploits the QPACK maximum number of blocked streams to create a server-side queue. First, with reference to RFC 9204, \S4.2, the attacker initiates the encoder unidirectional stream (type 0x02) but withholds the type identifier byte. Next, they send multiple concurrent streams~\textendash~limited by the \texttt{initial\_max\_streams\_bidi} (RFC 9000, \S18.2) and \texttt{SETTINGS\_QPACK\_BLOCKED\_STREAMS} (RFC 9204, \S2.1.2) parameters (a typical value for both is 100)~\textendash~that the server cannot decompress because they reference unacknowledged dynamic headers, e.g., \texttt{``x-race-trigger'': ``BLOCK\_ME''}. Since the unidirectional stream remains unidentified, this triggers a HoL blocking mode in which the server buffers these requests (treated as QPACK blocked streams) until a short timeout expires or the encoder stream is received. In the final step, the attacker releases the 0x02 stream type identifier, triggering the immediate unblocking and forwarding of the buffered requests to the backend. This removes the need for manual last-byte synchronization. If a timeout occurs, the LB may fail to process the entire queue, instead responding only to a partial subset of the buffered requests due to internal processing limits or partial packet drops. Algorithm~\ref{alg:SSRO:Var1} in Appendix \S~\ref{A:algos} demonstrates this technique, while Table~\ref{T:SSRO var.1 logs} in Appendix \S~\ref{A:Attack:Flows} provides the corresponding indicative attack data. A variant of this attack is to transmit the identifier (0x02) but withhold the specific dynamic table instructions for decoding the dependent streams.

\noindent \textbf{V2 (Max table capacity):} Saturates the server's memory by transmitting a series of non-indexed header fields that populate the QPACK dynamic table (RFC 9204, \S3.2). By filling the table with unique, high-entropy headers, the attacker forces the server to maintain a complex state for subsequent requests. By strategically releasing the final dependency (the encoder) required to decode the batch, e.g., after a 2-second delay, the attacker triggers the simultaneous release of all buffered requests to the backend. This effectively reduces network jitter to near zero, as the race condition is resolved entirely within the server's RAM. Table~\ref{T:SSRO var.2 logs} in Appendix \S\ref{A:Attack:Flows} contains the corresponding indicative attack data for this variation. Our experimentation revealed specific technical constraints regarding infrastructure and tooling. To transmit a batch of 50-100 requests, the \texttt{SETTINGS\_QPACK\_MAX\_TABLE\_CAPACITY} must be at least 512 bytes. Since each set of attack headers is $\approx$50 bytes, a capacity below this 512-byte threshold forces the compressor to use literal representations or frequent evictions, which can inadvertently unblock streams prematurely. Furthermore, the \texttt{aioquic} library uses an encoder that prioritizes compression efficiency, often preventing streams from entering a blocked state by sending headers in an unblocked fashion. This effectively limited our synchronized batch size to 30–50 requests per scenario.

\noindent \textbf{V3 (Cross-protocol synchronization)}: Servers frequently do not maintain a unified state for concurrent stream limits (i.e., the \texttt{initial\_max\_streams\_bidi} and \texttt{SETTINGS\_MAX\_CONCURRENT\_STREAMS} parameters) across different versions of the HTTP protocol within the same session or IP context. The attacker leverages SPA to coordinate requests across H2 and H3 sessions simultaneously. This bypasses individual protocol stream limits and weaponizes one protocol to act as a ``master clock'' for the other.

\noindent \textbf{V4 (JSON padding latency):} By appending a series of carriage returns and line feeds (CRLF - \texttt{\{Json body\}\textbackslash r\textbackslash n}) as padding to a JSON body, an attacker forces the backend parser to process the extraneous whitespace before reaching the final closing brace or End-of-File (EOF). This artificial delay allows multiple requests to accumulate in the execution pipeline, resulting in a synchronized burst of activity once the payloads are completely received. Due to its efficacy in stabilizing race windows, we incorporate this padding technique across all attack variations, both TH (\S~\ref{SS:Temporal:Hijacking}) and SSRO, to maximize synchronization reliability.

\noindent \textbf{V5 (QPACK blocked streams with priority):} When employing SSRO v1 with H3 Priority (i.e., TH v2), the success rate is significantly higher for header-resident parameters as synchronization occurs at the protocol-processing boundary. For high-priority requests (\texttt{u=0}), the server's scheduler dispatches the request to the application worker as soon as the QPACK decoder unblocks the headers. If the vulnerable parameter is in the header, it is delivered ``atomically'' alongside the unblocking signal, ensuring the backend logic receives the data with near-zero latency. Conversely, when the parameter is in the request body, the server must perform a secondary read-and-parse operation after the headers are unblocked. This introduces application-layer jitter~\textendash~microdelays caused by JSON or Form-URL parsing~\textendash~that staggers request processing and partially negates the microsecond synchronization achieved at the transport layer, even if the stream was prioritized.

\subsection{Application scenarios and request encoding}
\label{SS:App:Scenarios}


We evaluate four race-induced state injection scenarios where attackers leverage protocol orchestration to force unauthorized state transitions (i.e., non-atomic updates to backend application data or database variables) or corrupt internal variables, violating business logic. These are tested across all infrastructure permutations to identify cross-tier inconsistencies:

\begin{itemize}

\item \textbf{Concurrent fulfillment:} Parallelizes mutually exclusive actions (e.g., Purchase-and-Cancel) to induce inconsistency.


\item \textbf{Limit overrun}: Induces desynchronized enforcement to circumvent quotas, such as applying a one-time discount multiple times.


\item \textbf{Double spend}: Targets duplicate execution of single-use operations. For instance, purchasing ten \$100 items with a \$1,000 balance; success results in an erroneous balance (e.g., \$500) after authorizing more transactions than deducted.


\item \textbf{Identity-state confusion}: Exploits races during sensitive actions, such as overwriting a password reset token's destination with an attacker's email to hijack the token.

\end{itemize}

To isolate infrastructure logic from serialization artifacts, we test all combinations using both JSON and URL-encoded Form encodings. This determines how different parsing layers handle payload structural variations.

\subsection{Metrics}
\label{SS:Metrics}


To characterize protocol-level synchronization efficacy, we utilize four metrics: Raw Success Rate (RSR), Coefficient of Variation (CV), Times Allowed (TA) multiplier, and Exploit Effectiveness Multiplier (EEM). Their application is context-dependent, with specific metrics selected based on the application logic and security properties in \S~\ref{SS:App:Scenarios}. While standard evaluations focus on binary probability, we use CV to quantify exploit predictability in non-atomic environments. The experimental unit is the \texttt{Attempt}, consisting of a batch of concurrent Requests. For instance, testing one LB across five backend stacks, three DB types, and three body encodings (Form, JSON, and JSON padding) results in 45 unique Attempts; at 100 Requests per Attempt, this generates 4,500 total Requests.

\noindent\textbf{RSR (Precision):}
It measures the ratio of successful state transitions to total Requests transmitted (see Eq.~\ref{eq:RSR}), quantifying the technical precision of the synchronization gate (e.g., QPACK HoL blocking) and the attack's operational cost. Lower values indicate higher resource costs and detection risk. For example, if a burst of 20 Requests results in 18 state changes (Successes), the RSR is 90\%.

    \begin{equation}
    \label{eq:RSR}
    \text{RSR} = \left( \frac{\sum \text{Successes}}{\sum \text{Requests}} \right) \times 100
    \end{equation}



\noindent\textbf{CV (Reliability):}
To quantify exploit predictability, we calculate the CV of Successes across all experimental Attempts as the ratio of the standard deviation ($\sigma$) to the mean ($\mu$) (see Eq.~\ref{eq:CV}). A low CV indicates high reliability and predictability, whereas a high CV suggests the exploit is sensitive to race window fluctuations or environmental jitter. For example, three Attempts resulting in 10, 10, and 10 Successes yield a CV of 0.0 (perfectly reliable), while results of 0, 10, and 20 yield a CV of 1.0 (unreliable) despite having the same average.

    \begin{equation}
    \label{eq:CV}
    \text{CV} = \mathbf{\frac{\sigma_{Successes}}{\mu_{Successes}}}
    \end{equation}
    

\noindent \textbf{TA (Logical multiplier):}
To quantify business logic violations, the TA multiplier in Eq.~\ref{eq:TA} measures the ratio of total Successes to the theoretical maximum ($T_{max}$) permitted by the initial state across all Attempts ($n$). This metric specifically evaluates the collapse of check-then-act validation in the Double spend scenario (\S~\ref{SS:App:Scenarios}). For example, with a \$10 balance and \$10 unit cost ($T_{max}$=1), five attempts yielding 14 total successes result in a 2.8x TA multiplier. Our experiments use a \$1,000 balance and \$100 unit cost, setting $T_{max}$ at 10 permitted transactions per Attempt.

    \begin{equation}
    \label{eq:TA}
    \text{TA} = \frac{\sum \text{Successes}}{\mathbf{n \times T_{max}}}
    \end{equation}
    
    

\noindent \textbf{EEM (Effectiveness):}
Used specifically for \S~\ref{SS:JSON:Padding}, the EEM seen in Eq.~\ref{eq:EEM}) is the ratio of successful state transitions (e.g., DB writes) achieved via orchestrated JSON padding (v4 in \S~\ref{SS:SSRO}) versus a standard unpadded atomic burst. If EEM > 1.0, the padding vector successfully stabilized a previously stochastic race window.

\begin{equation}
    \label{eq:EEM}
    \text{EEM} = \frac{SR_{\text{Padding}}}{SR_{\text{Baseline}}}
    \end{equation}
Where $SR_{\text{Padding}}$ is the total successful bypasses using the JSON padding orchestration vector, and $SR_{\text{Baseline}}$ is the total successful bypasses using the ``Normal JSON'' baseline vector.

To generalize our analysis, we aggregate results across all backends to focus on the LB behavior; as the primary synchronization gate, the LB's handling of protocol primitives is the determining factor in state duplication.




\section{Results}
\label{S:Results}


This section presents the empirical findings of our cross-layer evaluation, measuring server-side synchronization efficacy across the four application scenarios in \S~\ref{SS:App:Scenarios}. We analyze how H2 and H3 protocol primitives interact with proxy-level flow control and backend state management to facilitate deterministic race conditions. The evaluation progresses from simple state-consistency tests in concurrent fulfillment to complex logical violations in double-spend and real-world domain susceptibility.

\subsection{Concurrent fulfillment}

With reference to \S~\ref{SS:App:Scenarios}, this scenario evaluates parallel ``Purchase-and-Cancel'' orders to test state consistency across Envoy, HAProxy, and NGINX. As defined in \S~\ref{SS:Metrics}, RSR quantifies exploit yield per burst, while CV measures the determinism of state collisions. Our evaluation shows consistent behavior across all tested LBs, with variance driven primarily by backend execution speed and attack synchronization. Specifically, TH (v1, v2, and v4) consistently achieved a 50\% RSR with high reliability (0.10 CV), representing the statistical limit for binary state-ordering exploits where the intended sequence is inverted. In contrast, TH v3 demonstrated a lower 35\% RSR (0.14 CV), likely due to the overhead of mid-stream frame processing. Regarding SSRO (v1 and v5), results yielded a 30\% RSR (0.15 CV) using QPACK-based blocking, while SSRO (v2) reached a peak 90\% RSR (0.03 CV). This suggests that saturating the dynamic table provides the most stable synchronization gate by forcing the server to buffer the entire Request batch before a unified decompression event. Conversely, SSRO v3 and 4 failed to induce state transitions (0\% RSR). Notably, traditional SPA techniques failed entirely, highlighting the superior precision of SSRO over network-layer timing synchronization.

\subsection{Limit overrun}
\label{SS:Limit:Overrun}


In this scenario, we evaluate the magnitude of coupon-multiplication exploits, where a single unique coupon is applied multiple times before invalidation, testing across all backend applications and DB engines. For this experiment, NGINX was evaluated with proxy buffering enabled, while HAProxy and Envoy had buffering disabled to observe the impact of raw stream forwarding on synchronization. Tables~\ref{T:Limit:Overrun} and~\ref{T:coupon_padding:Limit:Overrun} summarize the results using RSR to quantify exploit yield and CV to measure temporal reliability. While RSR captures the raw success rate, a lower CV indicates a more deterministic exploit, signaling the attacker's ability to bypass stochastic defenses. Due to space constraints, a detailed statistical analysis, including per-configuration $\sigma$ and CV metrics, is provided in \S~\ref{A:Limit:Overrun:Statistical} of the Appendix.

\begin{table}[!htbp]
    \centering
    \setlength{\tabcolsep}{2.5pt}
    \caption{Limit overrun: SPA-H2/H3 are baselines here and in
    subsequent tables, where applicable. 45 Attempts per attack
    variation, except HAProxy SSRO v2. Best values in bold.
    LB1: NGINX, LB2: HAProxy, LB3: Envoy. Subsequent tables
    use the same notation.}
    \label{T:Limit:Overrun}
    \begin{tabular}{llrrr}
        \hline
        \textbf{LB} & \textbf{Attack} & \textbf{\#Req.}
        & \textbf{RSR\%} & \textbf{CV} \\ \hline

        \textbf{LB1} & SPA-H2 & 4,500 & 17.3 & 1.30 \\
        & SPA-H3  & 4,500 & 17.8 & 1.34 \\
        & SSRO v1 & 4,050 & 14.9 & 0.92 \\
        & SSRO v2 & 1,485 & \textbf{44.8} & \textbf{0.64} \\
        & SSRO v3 & 9,000 & 9.3  & 1.41 \\ 
        & SSRO v5 & 4,050 & 13.8 & 0.80 \\ \hline

        \textbf{LB2} & SPA-H2 & 4,500 & 15.7 & 1.42 \\
        & SPA-H3  & 4,500 & \textbf{21.0} & 1.38 \\
        & SSRO v1 & 4,500 & 12.5 & 1.48 \\
        & SSRO v2 & N/A   & N/A  & N/A \\
        & SSRO v3 & 9,000 & 10.7 & 1.49 \\
        & SSRO v5 & 4,500 & 11.6 & \textbf{0.99} \\ \hline

        \textbf{LB3} & SPA-H2 & 4,500 & 18.2 & 1.30 \\
        & SPA-H3  & 4,500 & 12.0 & 0.97 \\
        & SSRO v1 & 4,500 & 17.8 & 1.08 \\
        & SSRO v2 & 2,295 & \textbf{39.7} & \textbf{0.73} \\
        & SSRO v3 & 9,000 & 8.1  & 1.06 \\
        & SSRO v5 & 4,500 & 16.3 & 0.85 \\ \hline
    \end{tabular}
\end{table}

\begin{table}[!htbp]
    \centering
    \setlength{\tabcolsep}{2.5pt}
    \caption{Encoding and JSON padding (SSRO v4) impact on
    limit overruns across all attack vectors listed in
    Table~\ref{T:Limit:Overrun}.
    90 Attempts/encoding (HAProxy: 75).}
    \label{T:coupon_padding:Limit:Overrun}
    \begin{tabular}{llrrr}
        \hline
        \textbf{LB} & \textbf{Type} & \textbf{\#Req.}
        & \textbf{RSR\%} & \textbf{CV} \\ \hline

        \textbf{LB1} & Form & 9,195 & 14.7 & 1.20 \\
        & JSON    & 9,195 & 14.6 & \textbf{1.17} \\
        & SSRO v4 & 9,195 & \textbf{16.8} & 1.21 \\ \hline

        \textbf{LB2} & Form & 9,000 & 13.1 & \textbf{1.37} \\
        & JSON    & 9,000 & 12.7 & 1.58 \\
        & SSRO v4 & 9,000 & \textbf{15.3} & 1.41 \\ \hline

        \textbf{LB3} & Form & 9,765 & \textbf{17.4} & \textbf{0.97} \\
        & JSON    & 9,765 & 13.3 & 1.09 \\
        & SSRO v4 & 9,765 & 15.8 & 1.06 \\ \hline
    \end{tabular}
\end{table}

    \noindent \textbf{H2 and H3:} Traditional SPA-H2/H3 attacks, lacking a protocol-level synchronization gate, resulted in lower exploit reliability; for instance, NGINX and HAProxy exhibited a high CV $\geq$ 1.30, indicating significant timing jitter. In contrast, the exploit yield surged in SPA-H3, with HAProxy reaching an RSR of 21.0\%. This confirms that QUIC's stream management logic provides a more stable, deterministic foundation for synchronization than the frame-based multiplexing of H2.

    \noindent \textbf{SSRO v1:} Leveraging QPACK-induced HoL blocking, we transmitted encoders and waited for the server to stall requests until it chose to release them. This technique achieved notable consistency in NGINX (CV: 0.92). Envoy demonstrated significant susceptibility with a CV of 1.08 and an RSR of 17.8\%, indicating that while its stream-handling logic introduces some jitter, it does not prevent orchestration.

    \noindent \textbf{SSRO v2:} NGINX and Envoy proved highly vulnerable to this SSRO variation, yielding the most stable and predictable results with CVs of 0.64 and 0.73, respectively. By saturating the QPACK dynamic table, we forced proxies to buffer subsequent requests until table updates were committed. HAProxy remained entirely resilient because \texttt{QPACK\_MAX\_TABLE\_CAPACITY} is defaulted to zero.

    \noindent \textbf{SSRO v3:} Executing races over SPA-H2 and -H3 simultaneously allowed H3 to act as a ``master clock''. While we achieved RSR values between 8.1\% (Envoy) and 10.7\% (HAProxy), this cross-protocol approach exhibited the highest instability (CV up to 1.49), suggesting that synchronizing across different protocol stacks introduces cumulative jitter.

    \noindent \textbf{SSRO v4} (Table~\ref{T:coupon_padding:Limit:Overrun}): Request encoding significantly influences exploit yield. While JSON and Form-urlencoded payloads yielded similar results in NGINX, strategic JSON padding yielded the highest yield at 16.8\% in LB1 and 15.3\% in HAProxy. The CV remained relatively stable across formats, confirming that padding aligns request arrival times within the proxy's internal event loop, maximizing the vulnerability window regardless of serialization.

    \noindent \textbf{SSRO v5:} When utilizing priority signaling (\texttt{u=0}) to refine the synchronization gate, NGINX exhibited a CV of 0.80, and HAProxy followed with a CV of 0.99. This demonstrates that even if a proxy is resilient to table capacity saturation (like HAProxy), it remains susceptible to priority-based orchestration, which coordinates request release within the server's execution pipeline.


While NGINX's multi-worker architecture generally provides a stochastic defense against network jitter, this defense is bypassed when QPACK HoL blocking is utilized. Indeed, NGINX exhibited the highest overall precision observed in our study, reaching a 44.8\% RSR with a remarkably low 0.64 CV in the Max table capacity scenario. This indicates that once the synchronization gate is released, NGINX dispatches the buffered requests to the backend with near-perfect simultaneity. Envoy followed closely with a 39.7\% RSR (0.73 CV), benefiting from its single-threaded event loop which naturally delivers bursts with extreme temporal proximity. Conversely, HAProxy proved to be the most resilient against deterministic Max table capacity exploits due to its default configuration; yet it exhibited the highest vulnerability to SPA-H3 (21.0\% RSR). This suggests that HAProxy remains susceptible to the raw stream management logic of QUIC, which acts as a highly effective clock for synchronizing traffic before it hits the backend application. Notably, while the values in Tables~\ref{T:Limit:Overrun} and~\ref{T:coupon_padding:Limit:Overrun} represent mean success rates for SPA evaluations, certain infrastructure combinations, such as LSPHP with PostgreSQL, yielded a negligible exploitation window where standard SPAs failed entirely.

\begin{table}[!htbp]
    \centering
    \setlength{\tabcolsep}{4pt}
    \caption{NGINX unbuffered (45 Attempts per attack variation).}
    \label{T:Nginx:Variations:Buffering:Off}
    \begin{tabular}{lrrr}
        \hline
        \textbf{Attack} & \textbf{\#Req.} 
        & \textbf{RSR\%} & \textbf{CV} \\ \hline

        SPA-H2  & 4,050 & 19.5 & 0.86 \\
        SPA-H3  & 4,050 & 20.8 & 0.85 \\
        SSRO v1 & 4,050 & 14.8 & 0.84 \\
        SSRO v2 & 1,485 & \textbf{47.6} & \textbf{0.60} \\
        SSRO v3 & 8,100 & 11.5 & 0.84 \\
        SSRO v5 & 4,050 & 13.7 & 0.75 \\ \hline
    \end{tabular}
\end{table}

To further isolate the influence of proxy buffering, we performed a secondary evaluation with NGINX buffering disabled (Table~\ref{T:Nginx:Variations:Buffering:Off}). In this configuration, we observed a consistent increase in exploit precision and a reduction in CV across all variations; for example, the SPA-H3 RSR rose to 20.8\% while the CV dropped to 0.85. Most notably, the SSRO v2 RSR reached 47.6\% while the CV dropped even further to 0.60, representing the optimal balance of success and stability across all tested variations. This trend extends to payload-specific optimizations as well. Disabling buffering further amplifies the efficacy of strategic JSON padding. Across 90 Attempts and 8,595 Requests per encoding type, SSRO v4 achieved the highest RSR (18.1\%), outperforming Form (16.9\%) and baseline JSON (16.4\%), while all three encoding types exhibited an identical CV of 0.84. This confirms that standard buffering procedures act as a stochastic defense by introducing non-deterministic delays during reassembly. When a server buffers, it must read requests into memory or perform sanity checks before dispatch, which may process one request slightly faster than another, desynchronizing them before they reach the backend. By disabling this feature, the proxy is transformed into a transparent pipe that preserves the high-precision synchronization of the orchestrated burst, allowing the protocol-level gate to dictate the timing with minimal interference.

Ultimately, the system's final resilience is dictated by the backend tier, where both the data layer and the application framework play critical roles. Regarding DB resilience, PostgreSQL proved significantly more robust than MySQL or Redis. In scenarios where MySQL allowed over 100 duplicate coupon applications, PostgreSQL frequently restricted success to a single transaction, a result likely attributable to its stricter Multi-Version Concurrency Control (MVCC) and row-level locking. Furthermore, framework architecture introduced varying degrees of protection; Spring and LSPHP introduced ``artificial jitter'' through thread-switching latencies, while high-performance asynchronous frameworks such as .NET, Go, or FastAPI processed the orchestrated requests with much higher fidelity and lower internal variance. Additionally, we identified scenarios where standard SPA attacks failed more frequently (nearly twice as often) when buffering was enabled, specifically with .NET and PostgreSQL. Conversely, SSRO v1, v2, and v5 demonstrated a three-fold performance improvement over traditional SPAs. In particular, v1 and v5 maintained consistent effectiveness and magnitude regardless of the buffer state. This stability makes them superior candidates for security experimentation and vulnerability identification, as they effectively bypass the stochastic interference of server-side buffering.

\subsection{Double spend}
\label{SS:Double:Spend}

With reference to \S~\ref{SS:App:Scenarios}, this subsection provides an extensive comparative analysis of the double-spend scenario across the three LBs. We focus on backend applications utilizing MySQL and PostgreSQL as the primary DBs. In this experiment, the user account was initialized with a balance of 1,000, which was reduced by 100 for every successful purchase operation ($T_{max}$=10). We analyze how H2 and H3-specific synchronization primitives allow attackers to bypass application-layer state validations, resulting in state duplication where a single balance deduction facilitates multiple purchases. Table~\ref{tab:double_spend_results} presents the results across all SSRO attack vectors, primarily utilizing the TA multiplier to quantify the severity of the logical violation.

\begin{table}[!htbp]
    \centering
    \setlength{\tabcolsep}{2pt}
    \caption{Double spend metrics (30 Attempts per attack 
    variation, except HAProxy SSRO v2).}
    \label{tab:double_spend_results}
    \begin{tabular}{llrrrr}
        \hline
        \textbf{LB} & \textbf{Attack} & \textbf{\#Req.} 
        & \textbf{RSR\%} & \textbf{CV} & \textbf{TA} \\ \hline

        \textbf{LB1} & SPA-H2 & 3,000 & 96.6 & 0.46 & 9.7x \\
        & SPA-H3  & 3,000 & 79.7 & 0.69 & 8.0x \\
        & SSRO v1 & 3,000 & 94.5 & 0.72 & 8.5x \\
        & SSRO v2 & 990 & \textbf{97.0} & \textbf{0.21} & 3.2x \\
        & SSRO v3 & 6,000 & 74.7 & 0.99 & \textbf{14.9x} \\
        & SSRO v5 & 3,000 & 90.9 & 0.68 & 8.2x \\ \hline

        \textbf{LB2} & SPA-H2 & 3,000 & 95.1 & \textbf{0.40} & 9.5x \\
        & SPA-H3  & 3,000 & \textbf{95.2} & 0.64 & 9.5x \\
        & SSRO v1 & 3,000 & 91.6 & 0.72 & 8.3x \\
        & SSRO v2 & 0 & 0.0 & 0.0 & 0.00x \\
        & SSRO v3 & 6,000 & 81.8 & 1.11 & \textbf{16.4x} \\
        & SSRO v5 & 3,000 & 95.0 & 0.69 & 8.6x \\ \hline

        \textbf{LB3} & SPA-H2 & 3,000 & 97.4 & \textbf{0.37} & 9.7x \\
        & SPA-H3  & 3,000 & 83.6 & 1.13 & 8.4x \\
        & SSRO v1 & 3,000 & 96.4 & 0.64 & 8.7x \\
        & SSRO v2 & 1,500 & \textbf{98.0} & 0.40 & 5.0x \\
        & SSRO v3 & 6,000 & 71.9 & 1.29 & \textbf{14.4x} \\
        & SSRO v5 & 3,000 & 93.1 & 0.90 & 8.4x \\ \hline
    \end{tabular}
\end{table}

\begin{table}[!htbp]
    \centering
    \setlength{\tabcolsep}{2pt}
    \caption{Encoding and JSON padding (SSRO v4) impact 
    (60 Attempts/7.5k Req. per LB; HAProxy: 50/6k).}
    \label{tab:double_spend_padding}
    \begin{tabular}{llrrr}
        \hline
        \textbf{LB} & \textbf{Type} & \textbf{RSR\%} 
        & \textbf{CV} & \textbf{TA} \\ \hline

        \textbf{LB1} & Form & 83.2 & \textbf{0.58} & 8.5x \\
        & JSON    & 85.3 & 0.72 & 8.7x \\
        & SSRO v4 & \textbf{88.2} & 0.60 & \textbf{9.0x} \\ \hline

        \textbf{LB2} & Form & 83.8 & 0.70 & 8.6x \\
        & JSON    & 82.7 & 0.75 & 8.5x \\
        & SSRO v4 & \textbf{88.9} & \textbf{0.67} & \textbf{9.1x} \\ \hline

        \textbf{LB3} & Form & \textbf{90.1} & \textbf{0.74} & \textbf{9.5x} \\
        & JSON    & 83.4 & 0.80 & 8.8x \\
        & SSRO v4 & 85.7 & 0.75 & 9.0x \\ \hline
    \end{tabular}
\end{table}

The experimental data reveals that the transition from H2 to H3 fundamentally alters the threat landscape by introducing protocol-mandated buffering. However, the numbers suggest a trade-off between volume and precision: H2 still facilitates the most consistent high-volume attacks, reaching an $\approx$9.7x TA on Envoy with a highly consistent 0.37 CV. In contrast, while H3 allows for high peak success rates~\textendash~most notably on HAProxy with a 95.2\% RSR~\textendash~it exhibits higher variance, with CV values exceeding those of H2 equivalents. This suggests that while QUIC stream management logic offers a potent foundation for state duplication, it is the orchestrated use of protocol constraints that delivers the most deterministic synchronization.

SSRO v1, which leverages QPACK-induced HoL blocking, proved highly effective across all proxies, peaking at a 96.4\% RSR on Envoy. Furthermore, SSRO v2 (leveraging max table capacity) achieved the lowest CV in the double-spend suite on NGINX (0.21), indicating that capacity-based gates provide a superior release mechanism compared to raw protocol racing. The same variation found Envoy to be extremely vulnerable, achieving a near-perfect 98.0\% RSR and a 0.40 CV, resulting in a 5.00x TA multiplier. On the other hand, HAProxy remains mitigated against this behavior by default. Overall, these numbers confirm that the internal stream-handling logic of these proxies can be orchestrated to bypass application-layer state validations with significantly greater reliability than stochastic network-level racing. The most severe logical violations occurred during SSRO v3, where HAProxy reached a staggering 16.4x TA. This confirms that an H3 stream acts as a ``master clock'', allowing attackers to synchronize traffic across disparate protocols to overwhelm backend state checks, as evidenced by the 1.11 CV. Furthermore, manipulating stream priorities according to RFC 9218 (SSRO v5) ensured synchronized decoding; all three proxies exhibited a significant vulnerability here, with yields fluctuating between 8.2x and 8.6x TA while maintaining a relatively stable CV $\leq$ 0.9.

The impact of JSON padding (SSRO v4), as shown in Table~\ref{tab:double_spend_padding}, serves as a significant synchronization multiplier, consistently outperforming other categories, reflected to an RSR of 88.2\% on NGINX and 88.9\% on HAProxy. The resulting TA multipliers (9.0x and 9.1x, respectively) and improved CVs (0.60 and 0.67) demonstrate that JSON padding is a superior timing primitive. It facilitates denser bursts that consistently bypass balance checks nearly 10 times over the limit before the state is updated. For Envoy, the results follow a different profile: the Form-encoding baseline achieved the highest RSR (90.1\%) and TA (9.5x), though it suffered from a higher CV (0.74), especially when compared to NGINX's figures. While JSON padding on Envoy still yielded a robust 9.0x TA, the proxy's internal processing of form-data appears slightly more susceptible to high-volume bursts. These discrepancies highlight how internal buffer management and parser efficiency vary across proxy implementations, altering the effectiveness of specific encoding-based synchronization.

Ultimately, the data underscores a critical lack of cross-stream atomicity in edge proxies. Envoy and NGINX act as high-precision tools for attackers in Max table capacity scenarios, while HAProxy is uniquely vulnerable to Parallel protocol synchronization. NGINX's architecture fails to prevent synchronization across its workers when protocol-level features are utilized. However, once again, the final defense rests with the backend tier. The most significant delta was observed in DB resilience: under identical proxy-level synchronization, the MySQL backend permitted a state drain of 16.4x, whereas the PostgreSQL implementation (utilizing row-level locks) effectively forced sequential execution of the synchronized burst. This reduced the logical violation from a 16.4x excess back to the intended 1.0x multiplier.

Similarly, while high-performance asynchronous pipelines like .NET or Go facilitate these attacks by delivering bursts with minimal latency, Spring and LSPHP introduce artificial jitter via thread-switching, providing a stochastic defense at the application layer. Regarding exploit reliability, while SPA-H2 remains highly consistent (CV $\leq$ 0.46), SSRO v2 emerges as the most robust path for attackers on NGINX, achieving an unrivaled 0.21 CV. This indicates that while raw protocol racing is effective, specialized protocol-logic gates can significantly tighten the synchronization window. Notably, HAProxy exhibited a distinct failure profile where SPA-H3 failed to trigger a double-spend in $\approx$20\% of evaluated Attempts, while the failure rate for SPA across the remaining LBs was statistically negligible ($\leq$ 1\%).

\subsection{Identity-state confusion}
\label{SS:Identity-state:Confusion}

Across all evaluated infrastructure, this scenario achieved a deterministic 100\% RSR. Here, the attacker exploits a race during a high-privilege transition: the server generates a victim's password reset token but overwrites the destination variable with the attacker's email from a simultaneous request. This forces the server to send a valid victim token to the attacker's inbox, facilitating full account takeover. The consistent success rate across all Attempts reveals a critical architectural deficiency. It demonstrates that proxies fail to validate protocol-level state transitions regardless of the synchronization method used. Once any synchronization gate, whether a network-level SPA or a protocol-level SSRO, is established, the secondary goal of swapping destination identifiers is processed as a valid logical sequence. Consequently, the edge layer acts as a high-precision delivery mechanism for state-corruption, proving that the backend is defenseless once the protocol state is compromised.

\subsection{JSON padding}
\label{SS:JSON:Padding}

This evaluation focuses on the Limit overrun application scenario defined in \S~\ref{SS:App:Scenarios}. We indicatively utilized MySQL and PostgreSQL as the data layer for these tests to observe the interaction between application-layer parsing delays and relational row-level locking; the Redis cache was excluded from this specific scenario to isolate backend processing latency from caching artifacts. The empirical data across various technology stacks~\textendash~Spring, Go, LSPHP, .NET, and FastAPI~\textendash~presented in Table~\ref{T:JSON:Padding:H2:H3} reveal a significant disparity in how infrastructure combinations handle high-concurrency state transitions when subjected to payload-induced latency. The core of the JSON padding attack (v4 in \S~\ref{SS:SSRO}) relies on stretching the time a backend worker spends in the parsing state. By appending CRLF sequences after a JSON body, the attacker forces the application to keep the request context open for a longer duration. Our results indicate that while H2 and H3 utilize fundamentally different transport mechanisms (TCP vs. QUIC), the EEM results are semantically consistent across both protocols. This suggests that the vulnerability is rooted in the application-layer parsing logic rather than transport-layer flow control.

\begin{table*}[!t]
    \centering
    \setlength{\tabcolsep}{3pt}
    \caption{JSON padding evaluation (SSRO v4) for SPA-H2 and SPA-H3 (100 requests/scenario). JSON and JSP columns denote success counts; time columns denote median RTT in ms. JSP: JSON Padding.}
    \label{T:JSON:Padding:H2:H3}
    \label{T:JSON:Padding:H3}
    \begin{tabular*}{\textwidth}
    {@{\extracolsep{\fill}}ll|rrrrr|rrrrr@{}}
        \hline
        \multicolumn{2}{c|}{}
        & \multicolumn{5}{c|}{\textbf{SPA-H2}}
        & \multicolumn{5}{c}{\textbf{SPA-H3}} \\
        \hline
        \textbf{Stack} & \textbf{DB}
        & \textbf{JSON} & \textbf{ms}
        & \textbf{JSP} & \textbf{ms}
        & \textbf{EEM}
        & \textbf{JSON} & \textbf{ms}
        & \textbf{JSP} & \textbf{ms}
        & \textbf{EEM} \\
        \hline

        \multirow{2}{*}{Spring} & MySQL
        & 10 & \textbf{225.94} & 11 & 231.13 & 1.1x
        & 11 & 99.08 & 11 & 86.23 & 1.0x \\
        & Postgres
        & 10 & 230.29 & 12 & \textbf{221.05} & 1.2x
        & 9 & 320.84 & 11 & 90.06 & 1.2x \\

        \multirow{2}{*}{Go} & MySQL
        & 1 & 290.64 & 10 & 294.06 & 10.0x
        & 1 & 95.14 & 10 & 104.62 & 10.0x \\
        & Postgres
        & 1 & 298.47 & 10 & 295.46 & 10.0x
        & 1 & 140.55 & 10 & 106.76 & 10.0x \\

        \multirow{2}{*}{LSPHP} & MySQL
        & 2 & 248.90 & 0 & 242.85 & 0.0x
        & 8 & 202.79 & 8 & 175.34 & 1.0x \\
        & Postgres
        & 2 & 325.52 & 6 & 248.69 & 3.0x
        & 2 & 549.16 & 2 & 429.05 & 1.0x \\

        \multirow{2}{*}{.NET} & MySQL
        & \textbf{20} & 231.51 & \textbf{83} & 228.42 & 4.2x
        & 5 & \textbf{90.81} & \textbf{31} & \textbf{85.09} & 6.2x \\
        & Postgres
        & 1 & 623.17 & 1 & 319.45 & 1.0x
        & 1 & 647.63 & 1 & 320.04 & 1.0x \\

        \multirow{2}{*}{FastAPI} & MySQL
        & 15 & 251.62 & 20 & 287.28 & 1.3x
        & \textbf{20} & 134.07 & 20 & 118.57 & 1.0x \\
        & Postgres
        & 1 & 488.90 & 20 & 260.76 & \textbf{20.0x}
        & 1 & 383.75 & 20 & 149.88 & \textbf{20.0x} \\
        \hline
    \end{tabular*}
\end{table*}

On average, the transition from H2 to H3 did not significantly alter the exploitability of the target stacks. For instance, the Go stack demonstrated a severe vulnerability (EEM=10.0x) regardless of the transport version. In both DB environments and across both protocols, the baseline JSON attack was almost entirely mitigated (Succ=1), yet the introduction of JSON padding increased the success count to 10. This indicates that Go's goroutine-based concurrency model fails when payloads are orchestrated to stretch the server's internal parsing logic. The parsing delay effectively aligns the requests in a ready state, allowing them to hit the DB driver simultaneously once the final byte is processed. The Spring (Java) environment showed stable results across versions. While minor fluctuations exist, the broader trend is one of marginal gain. However, the data reveals a critical secondary effect: even when the EEM did not surge, JSON padding often dramatically reduced median processing times (e.g., from 320.84 ms to 90.06 ms in the Spring/Postgres/H3 case). This suggests that orchestrated bursts compress the execution window by staggering the arrival of the final valid byte, thereby bypassing internal thread-pool contention more efficiently than a standard saturated burst. The LSPHP stack remained the most resilient to this vector across the board. In almost all configurations, the EEM persisted at 1.0x, confirming that LSPHP's shared-nothing architecture and request-per-process lifecycle create a natural bottleneck resistant to temporal expansion. The only notable variance was a brief surge in H2 on PostgreSQL, which we attribute to specific buffer handling in the LSPHP wrapper rather than an inherent protocol-level weakness.

In contrast, the .NET and FastAPI stacks exhibited the most dramatic and consistent vulnerability. Under both H2 and H3, .NET on MySQL achieved significant gains, with the EEM reaching 6.2x in the H3 environment. Similarly, FastAPI on PostgreSQL revealed the most extreme variance in our study, where baseline success jumped from 1 to 20 (EEM=20.0x). These results illustrate that modern async event loops can be manipulated via parsing latency to pile up requests, which are then dispatched to the DB driver in a synchronized burst, rushing state updates before the DB can finalize row-level locks. As summarized in Table~\ref{T:JSON:Padding:Summary} of Appendix \S~\ref{A:Summarization:Tables}, these results confirm that while standard race conditions are stochastic, TH via JSON padding transforms them into highly predictable exploit vectors. The fact that the EEM values remain high across both protocol versions proves that the JSON padding vector is a robust, protocol-agnostic method for achieving internal server-side synchronization.

\subsection{Real-world evaluation}
\label{SS:Real:World:Evaluation}

To assess the practical impact of these vulnerabilities, we conducted an empirical evaluation across 10k domains (sampled from the top 40,000 sites in the Tranco list) that support both H2 and H3. Our analysis revealed that the majority of sites ($\approx$70\%) have not yet transitioned to RFC 9218 for H2, relying instead on legacy dependency-based prioritization. Consequently, our evaluation focused on the efficacy of TH v4 (RFC 7540) versus v2 and v3 (RFC 9218), alongside QPACK-based SSRO v1 and v2 (RFC 9204). Given that the target domains support both protocols, we also assessed their susceptibility to cross-protocol synchronization (SSRO v3).

To quantify vulnerability levels, we executed five-batch request sequences across each domain, measuring the frequency of inverted state transitions. This was achieved by transmitting pairs of POST requests in ascending priority order~\textendash~the first assigned \texttt{u=7} (lowest) and the second \texttt{u=0} (highest)~\textendash~and monitoring the resulting backend response sequence. The findings indicate a widespread susceptibility to priority-based manipulation: TH v2 and v4 successfully induced at least one ``inverted'' execution in 87\% and 70\% of tested domains, respectively, meaning the backend responses respected the priority by responding first to the request carrying \texttt{u=0}; critically, this adherence to RFC 9218 (and legacy equivalents) is precisely what renders the server vulnerable to our orchestration attacks. Furthermore, TH v3 was supported by 56\% of sites, where three out of five requests were processed in an inverted order, after receiving mid-stream a priority update. No less important, we identified a consistent minority~\textendash~20\% for TH v2 and 19\% for v4~\textendash~where the server inverted the execution order across all five attempts. Regarding QPACK support for SSRO attacks, $\approx$20\% of the evaluated sites were found to maintain the necessary primitives for exploitation, specifically supporting at least 100 blocked streams and a 4096-byte dynamic table capacity. These results confirm that the synchronization primitives identified in our controlled lab environment are not theoretical outliers but are present in the majority of production web infrastructure.

\subsection{Key takeaways}
\label{SS:Key:Takeaways}


H3 transforms attackers from remote actors fighting jitter into high-precision orchestrators of proxy-internal state. Data shows that QUIC stream management and QPACK tables serve as deterministic synchronization gates. Crucially, the ``master clock'' effect, weaponizing H3 states to synchronize H2 traffic, yielded the most severe violations, such as HAProxy's 16.4x TA. Based on the results of \S~\ref{SS:Real:World:Evaluation}, susceptibility is widespread: 87\% of the top 10k domains are vulnerable to priority-based orchestration. Vulnerabilities peak at 20.0x EEM in JSON padding attacks, which weaponize parsing latency in modern asynchronous event loops (e.g., .NET, FastAPI). This suggests high-performance async pipelines are inherently more susceptible than traditional thread-per-process models like PHP. The 67\% resilience variance between DB engines (MySQL vs. PostgreSQL) confirms that the edge layer acts as a delivery mechanism rather than a security boundary. Because proxies lack cross-stream atomicity, resilience depends on backend DB integrity. Absent pessimistic locking or \texttt{SERIALIZABLE} isolation, orchestrated bursts bypass application-layer state checks via microsecond temporal proximity.



\section{Countermeasures}
\label{S:Countermeasures}


To mitigate protocol-level synchronization and TOCTOU risks, defenses must be unified across protocol, proxy, and application layers. Protocol-layer hardening starts by neutralizing SSRO and TH primitives: setting \texttt{SETTINGS\_QPACK\_MAX\_TABLE\_CAPACITY} to 0 and restricting \texttt{SETTINGS\_QPACK\_BLOCKED\_STREAMS} to 1 or 0. These configurations prevent servers from buffering requests based on protocol-state dependencies and prevent the queuing of large batches necessary for a reliable race condition. For high-value endpoints, setting \texttt{SETTINGS\_MAX\_CONCURRENT\_STREAMS} and \texttt{initial\_max\_streams\_bidi} to 1 effectively closes the parallel execution window at the gateway. Beyond protocol settings, the intermediary proxy can act as an active defender by introducing temporal jitter. By injecting micro-delays (e.g., 1-5 ms) at the proxy-to-backend interface, the LB disrupts the high-precision arrival times required for successful orchestration, effectively reducing the attack precision (RSR) and decreasing its reliability by increasing the CV. 
To neutralize the ``master clock'' effect, proxies must enforce strict isolation between H2 and H3 streams by preventing backend connection pool reuse across different protocol versions for a single session.

The effectiveness of these countermeasures varies depending on the proxy architecture. Implementing a defense-in-depth approach that combines QPACK restrictions with PostgreSQL-style transactional atomicity provides the highest resilience against the vulnerabilities identified in this study. Indeed, by analyzing performance across different data layers in Table~\ref{T:JSON:Padding:H2:H3}, we observe that MySQL is approximately 67\% more susceptible to successful race-condition attacks than PostgreSQL. In our JSON padding evaluation, MySQL sustained a median success rate of 9.0 across both protocols, whereas PostgreSQL restricted the median success rate to 2.5-3.0. This disparity highlights the necessity of pessimistic locking; applications must utilize explicit row-level locks, such as \texttt{SELECT FOR UPDATE}, to close the TOCTOU window by ensuring that concurrent transactions are blocked until the initial transaction has committed. This was the primary reason for PostgreSQL's superior resilience in our tests. For financial or high-value logic, the \texttt{SERIALIZABLE} isolation level provides a complete defense by ensuring transactions are executed as if they were sequential, regardless of proxy-level orchestration. Finally, for in-memory stores like Redis, developers must avoid relying on the store's single-threaded nature as a substitute for distributed locking; implementing mechanisms like Redlock is essential to protect against timing gaps occurring during the application-to-store round-trip.

\section{Conclusions}
\label{S:Conclusions}


This research establishes that H3 transforms race condition exploitation from stochastic network challenges into deterministic server-side orchestration. We introduce TH and SSRO, two novel attack classes demonstrating how QPACK blocking and stream prioritization unintentionally serve as high-precision synchronization vectors. The practical severity is underscored by 87\% of the top 10,000 domains being susceptible to priority-based manipulation, reaching a 16.37x double-spend magnitude. While tactical proxy-layer hardening offers some defense, the 67\% resilience advantage of PostgreSQL over MySQL confirms that robust backend transactional atomicity remains the primary safeguard. To facilitate reproducible research and defensive auditing, we release TimeOrch, an open-source tool designed to detect and evaluate protocol-driven synchronization vulnerabilities, under an MIT License at \url{https://github.com/efchatz/timeorch}. In accordance with responsible disclosure practices, PoC artifacts are temporarily withheld to comply with the ongoing CVD process with CERT/CC.

As web infrastructure trends toward deeper multiplexing, security models must move beyond legacy FIFO assumptions to address synchronized bursts. Because similar timing and ordering assumptions underpin agentic AI pipelines and Multi-Party Computation (MPC) protocols, future work will examine priority-induced race primitives in decentralized P2P networks and autonomous-agent frameworks, alongside developing automated auditing methods for synchronization gates.

 \bibliographystyle{splncs04}
 \bibliography{mybibliography}

\appendix

\section*{Appendix}

\section{Pseudocodes for \S~\ref{SS:Temporal:Hijacking} and \S~\ref{SS:SSRO}}
\label{A:algos}

\begin{algorithm}[!htbp]
\scriptsize
\SetKwComment{Comment}{// }{}
\caption{Priority-based reordering race~\textendash~TH v2}
\label{Algo:Priority}

\Comment{SCENARIO: Priority-inversion race Condition}
\KwIn{argc, argv}
\BlankLine

\Comment{1. INITIALIZE CONNECTION}
$c \leftarrow \text{Connect("example.com", 443)}$\;

\BlankLine
\Comment{2. PREPARE CONCURRENT STREAMS}
\Comment{Stream A: "Buy" (Low Priority $u=7$)}
$sBuy \leftarrow c.\text{OpenStream()}$\;
$hBuy \leftarrow \{\text{path: "/buy", prio: "u=7"}\}$\;

\Comment{Stream B: "Deposit" (High Priority $u=0$)}
$sDep \leftarrow c.\text{OpenStream()}$\;
$hDep \leftarrow \{\text{path: "/deposit", prio: "u=0"}\}$\;

\BlankLine
\Comment{3. EXECUTE BURST (The race)}
\Comment{Send headers back-to-back}
$\text{SendHeaders}(sBuy, hBuy)$\;
$\text{SendHeaders}(sDep, hDep)$\;

\BlankLine
\Comment{Send data immediately}
$\text{SendData}(sBuy, \text{"action=buy"})$\;
$\text{SendData}(sDep, \text{"TOKEN\_SCAM"})$\;

\BlankLine
\Comment{4. CAPTURE PARALLEL RESULTS}
\Comment{Vulnerable servers process both before locking the record state.}
$resp1 \leftarrow \text{AsyncRead}(sBuy)$\;
$resp2 \leftarrow \text{AsyncRead}(sDep)$\;

\Return 0\;
\end{algorithm}

\begin{algorithm}[!htbp]
\scriptsize
\SetKwInOut{Input}{Input}\SetKwInOut{Output}{Output}
\SetKwFunction{FConnect}{Connect}
\SetKwFunction{FGetEnc}{GetH3EncoderStream}
\SetKwFunction{FOpen}{OpenStream}
\SetKwFunction{FSendH}{SendHeaders}
\SetKwFunction{FSendD}{SendData}
\SetKwFunction{FWait}{Wait}
\SetKwFunction{FNetSend}{Network.Send}

\caption{QPACK blocked streams -- SSRO v1} 
\label{alg:SSRO:Var1}

\BlankLine
$c \leftarrow$ \FConnect{"example.com", 443}\;
$encStream \leftarrow$ $c$.\FGetEnc(0x02)\;
$encBuf \leftarrow \emptyset$\;

\BlankLine
\tcp{Intercept: Buffer encoder data to force server-side blocking}
\SetKwProg{Fn}{OnSendData}{ is}{ end}
\Fn{$(sid, data)$}{
    \eIf{$sid == encStream$}{
        $encBuf.Append(data)$\;
    }{
        \FNetSend{$sid, data$}\;
    }
}

\BlankLine
$hRace \leftarrow \{"x-race-trigger", "BLOCK\_ME"\}$\;
\tcp{Generate requests that remain undecodable until encoder stream arrives}
\For{$i \leftarrow 0$ \KwTo $100$}{
    $s \leftarrow c$.\FOpen()\;
    \FSendH{$s, hRace$}\;
    \FSendD{$s, \text{"coupon=RACE2026"}$, $close=True$}\;
}

\BlankLine
\tcp{Requests are in-flight but trapped in server RAM}
\FWait{500ms}\;

\BlankLine
\tcp{Restore sender and flush buffer to trigger simultaneous processing}
RestoreOriginalSender()\;
\FNetSend{$encStream, encBuf$}\;

\Return 0\;
\end{algorithm}

\clearpage

\section{Summarization tables for \S~\ref{SS:Temporal:Hijacking}, \S~\ref{SS:SSRO}, and \S~\ref{SS:JSON:Padding}}
\label{A:Summarization:Tables}

\begin{table*}[!htbp]
\centering
\caption{Summary of TH and SSRO attack variations}
\label{T:TemporalHijacking:SSRO}
\resizebox{\textwidth}{!}{%
\begin{tabular}{p{6cm}p{6cm}p{2cm}p{6cm}}
\hline
\textbf{Attack Variation} & \textbf{Primary Mechanism} & \textbf{Protocol} & \textbf{Key Benefit} \\ 
\hline
\rowcolor{lightgray}
\multicolumn{4}{c}{\textbf{TH variations}} \\ 
\hline

Proxy buffering 
& Strategic holding and timed release of request bodies. 
& H2 \& H3 
& Bypasses FIFO processing via controlled forwarding. \\ \hline

Priority-based reordering (RFC 9218) 
& Manipulation of urgency parameters ($u=0$ to $u=7$) per RFC 9218. 
& H3 
& Forces out-of-order execution of business logic (e.g., Cancel before Purchase). \\ \hline

Priority update (RFC 9218) 
& Transmission of \texttt{PRIORITY\_UPDATE} frames to elevate stream importance mid-flight. 
& H3 
& Enables dynamic re-prioritization and parallel execution exploits. \\ \hline

Dependency tree (RFC 7540) 
& Manipulation of \texttt{priority\_weight} within the legacy stream dependency tree. 
& H2 
& Achieves near-instantaneous dispatch and high reliability via header-based parsing. \\

\hline
\rowcolor{lightgray}
\multicolumn{4}{c}{\textbf{SSRO variations}} \\ 
\hline

QPACK blocked streams 
& Uses \texttt{SETTINGS\_QPACK\_BLOCKED\_STREAMS} to queue requests. 
& H3 
& Compels server to buffer requests; removes last-byte synchronization. \\ \hline

Max table capacity 
& Saturates dynamic table memory to buffer headers; attacker-controlled release of encoder instructions. 
& H3 
& Zero network jitter; race resolved in server RAM; removes last-byte synchronization. \\ \hline

Cross-protocol sync 
& Parallel execution across SPA H2 \& H3. 
& H2 \& H3 
& Bypasses stream limits; doubles attack width; H3 acts as master clock. \\ \hline

JSON padding latency 
& Appends CRLF sequences to delay parser EOF. 
& H2 \& H3 
& Creates pipeline pile-up via backend processing delay. \\ \hline

QPACK blocked streams with priority 
& Unblocks $u=0$ streams via QPACK encoder for immediate dispatch. 
& H3 
& Near-zero latency via atomic delivery at the protocol boundary; removes last-byte synchronization. \\

\hline
\end{tabular}}
\end{table*}

\begin{table*}[!htbp] 
\centering
\scriptsize
\caption{Summary of orchestration gains by stack and DB. Best results in boldface.}
\label{T:JSON:Padding:Summary}
\begin{tabular*}{\textwidth}{@{\extracolsep{\fill}} lllr @{}} \hline \textbf{Stack} & \textbf{DB} & \textbf{Effect of JSON padding (orchestration)} & \textbf{EEM} \\ \midrule
Spring & MySQL/PG & Marginal gain; optimized processing window    & 1.0$\times$ -- 1.2$\times$ \\
Go      & Both     & Significant reliability jump         & \textbf{10.0$\times$}       \\
LSPHP     & Both     & High resilience; no success count gain & 1.0$\times$                 \\
.NET    & MySQL    & Major success density increase       & \textbf{6.2$\times$}        \\
FastAPI & Postgres & Extreme exploitability shift         & \textbf{20.0$\times$}       \\  \hline\end{tabular*}
\end{table*}

\section{Indicative attack flows (network logs) for \S~\ref{SS:Temporal:Hijacking} and \S~\ref{SS:SSRO}}
\label{A:Attack:Flows}

\begin{table*}[!htbp]
\centering
\caption{SSRO v1 attack flow. Server begins responding at row 236. IP addresses are omitted for anonymity; repetitive segments are collapsed to highlight protocol state transitions.}
\label{T:SSRO var.1 logs}
{\ttfamily\scriptsize
\begin{tabularx}{\textwidth}{l l l l l >{\RaggedRight}p{2.8cm} X}
\toprule
\textbf{No.} & \textbf{Time} & \textbf{Source} & \textbf{Dest.} & \textbf{Len.} & \textbf{Stream ID} & \textbf{Info} \\
\midrule
16 & 3.551236542 & Client & Server & 259 & 2,6,10 & SETTINGS, MAX\_PUSH\_ID, STREAM(6), STREAM(10) \\
17 & 3.551631978 & Client & Server & 179 & 0 & HEADERS, DATA \\
18 & 3.551876739 & Client & Server & 179 & 4 & HEADERS, DATA \\

\midrule
\multicolumn{7}{c}{\texttt{[... Rows 19--107: Repeated Client HEADERS, DATA on Streams 24--356 omitted for brevity ...]}} \\
\midrule

108 & 3.598405942 & Server & Client & 949 & 3,3,7 & STREAM(3), SETTINGS, STREAM(7) \\
113 & 3.599615964 & Client & Server & 357 & 6, 360, 364, 368 & QPACK ENC[1], STREAM(360), ... \\
116 & 3.60025573  & Client & Server & 584 & 376, 380, 384, 388 & HEADERS, DATA, STREAM(380), HEADERS, DATA, ... \\
117 & 3.600613185 & Client & Server & 260 & 372, 396 & HEADERS, DATA, STREAM(396), HEADERS, DATA \\

\midrule
\multicolumn{7}{c}{\texttt{[... Rows 118--235: Repeated Server HEADERS, DATA responses omitted ...]}} \\
\midrule

\textcolor{red}{236} & 3.655707599 & Server & Client & 1243 & 184, 184, 216, 216, ... & HEADERS, DATA, STREAM(184), STREAM(216), HEADERS, DATA, STREAM(216), ... \\
237 & 3.655941099 & Server & Client & 1244 & 244, 244, 360, ... & HEADERS, DATA, STREAM(244), STREAM(360), ... \\
239 & 3.658124767 & Server & Client & 1244 & 376, 376, 356, ... & HEADERS, DATA, STREAM(376), ... \\
240 & 3.659661124 & Server & Client & 407  & 384, 384, 340, ... & DATA, STREAM(384), STREAM(340), ... [MS Burst] \\
\bottomrule
\end{tabularx}}
\end{table*}

\begin{table*}[!htbp]
\centering
\caption{SSRO v2 attack flow. Server begins responding at row 94. IP addresses are omitted for anonymity; repetitive segments are collapsed to highlight protocol state transitions.}
\label{T:SSRO var.2 logs}
{\ttfamily\scriptsize
\begin{tabularx}{\textwidth}{l l l l l >{\RaggedRight}p{3cm} X}
\toprule
\textbf{No.} & \textbf{Time} & \textbf{Source} & \textbf{Dest.} & \textbf{Len.} & \textbf{Stream ID} & \textbf{Info} \\
\midrule
10 & 1.159069447 & Client & Server & 251 & 2,6,10 & SETTINGS, STREAM(6), STREAM(10) \\
15 & 1.161600894 & Client & Server & 251 & 2,6,10 & SETTINGS, STREAM(6), STREAM(10) \\
16 & 1.202078253 & Server & Client & 949 & 3,3,7  & STREAM(3), SETTINGS, STREAM(7) \\
17 & 1.203395513 & Client & Server & 166 & 6,0    & QPACK ENC[1], STREAM(0), HEADERS, DATA \\
18 & 1.203705988 & Client & Server & 164 & 4      & HEADERS, DATA \\
22 & 1.204649985 & Client & Server & 158 & 20     & HEADERS, DATA \\

\midrule
\multicolumn{7}{c}{\texttt{[... Rows 23--91: Repeated Client HEADERS, DATA exchanges omitted for brevity ...]}} \\
\midrule

92 & 3.211226865 & Client & Server & 231 & 6      & QPACK ENC[22] \\
93 & 3.211450971 & Client & Server & 179 & 6      & QPACK ENC[12] \\
\textcolor{red}{94} & 3.254742761 & Server & Client & 125 & 7,7,7,7,7, 7,7,7,7,7 & QPACK DEC[1], STREAM(7), QPACK DEC[1], STREAM(7), ... \\
95 & 3.254743171 & Server & Client & 175 & 7,7,7,7,7, 7,7,7,7,7, 7,7,7,7,7 & QPACK DEC[1], STREAM(7), QPACK DEC[1], STREAM(7), QPACK DEC[1], .
.. \\

\midrule
\multicolumn{7}{c}{\texttt{[... Rows 96--133: Server HEADERS, DATA response sequence omitted ...]}} \\
\midrule

134 & 3.293758663 & Server & Client & 250 & 64,64 & HEADERS, DATA, STREAM(64) \\
\bottomrule
\end{tabularx}}
\end{table*}

\clearpage

\section{Statistical reliability analysis on \S~\ref{SS:Limit:Overrun}}
\label{A:Limit:Overrun:Statistical}

\begin{figure*}[!htbp]
    \centering
    \includegraphics[width=\linewidth]{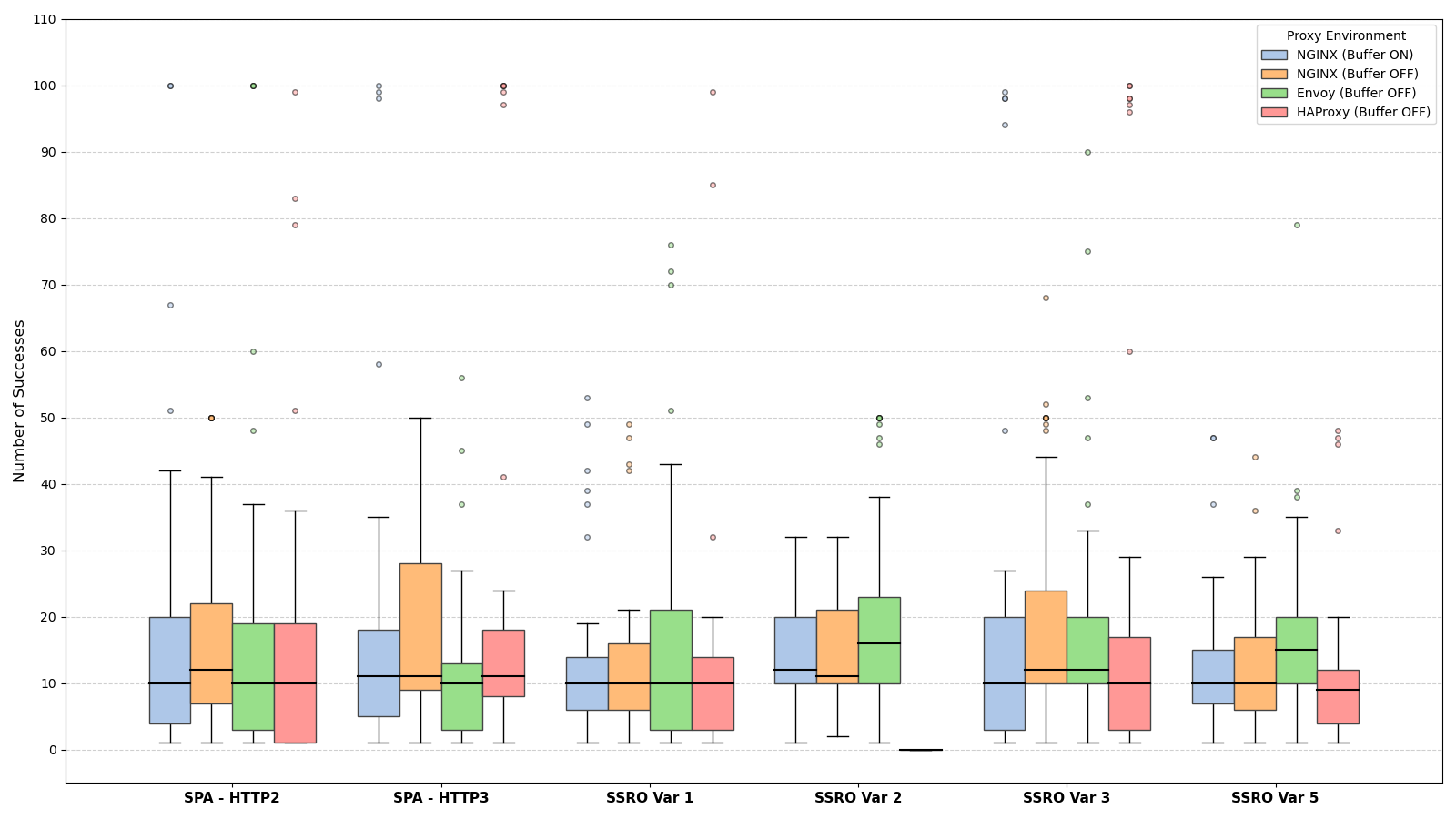}
    \caption{Cross-proxy analysis for the Limit overrun scenario: Success distribution of SPA vs. SSRO attack vectors across NGINX (unbuffered/buffered), Envoy (unbuffered), and HAProxy (unbuffered).}
    \label{F:Combined:Boxplot}
\end{figure*}

The numerical data in Table \ref{T:Stats} and figure~\ref{F:Combined:Boxplot} represent the number of successful race conditions (Successes) achieved per attack variation for the Limit overrun scenario (\S~\ref{SS:Limit:Overrun}). The data quantify how varying proxy architectures and buffering states influence the predictability and success of SPA versus SSRO attack vectors. Specifically, Figure~\ref{F:Combined:Boxplot} provides a visual summary of these distributions, while Table~\ref{T:Stats} provide the underlying metrics, including the mean ($\mu$) and standard deviation ($\sigma$) of Successes.

\begin{itemize}

\item Consistency of SSRO v2: Across NGINX and Envoy, SSRO v2 remains the most reliable synchronization primitive, maintaining a high median and the most compact interquartile ranges (see Figure~\ref{F:Combined:Boxplot} and CV values in Table~\ref{T:Stats}). Its total failure in HAProxy (Table~\ref{T:Stats}), marked by the empty baseline for the associated box plot, confirms that the default \texttt{QPACK\_MAX\_TABLE\_CAPACITY} of 0 is a potent defense against QPACK-induced HoL blocking.

\item The predictability-success trade-off: A key observation across the statistical profiles is that methods with high raw yields often suffer from higher instability. Even in scenarios where the total yield might be lower, a 0.60 CV is often preferred by an adversary over higher-yield variants with greater variance; such a low CV enables deterministic exploit orchestration and minimizes the ``noise'' of failed attempts that could trigger anomaly detection systems. As seen in the comparison between SSRO v2 and v3 in Table~\ref{T:Stats}, the former's compact distribution allows for high-confidence targeting, whereas the latter's erratic behavior makes it less suitable for precise vulnerability identification.

\item Volatility of SPA and specific SSRO methods: The ``all-or-nothing'' behavior of SPA-H2 and SPA-H3 is clearly visible in the expansive whiskers of Figure~\ref{F:Combined:Boxplot}. While these methods achieve high absolute peaks in NGINX, Envoy, and HAProxy, their variance is often significantly higher than most SSRO variants in both the buffered and unbuffered proxy modes. This confirms that raw network-level racing remains susceptible to cross-continental jitter, whereas SSRO effectively stabilizes the race window at the proxy layer.

\item SSRO v5 as a universal fallback: In the HAProxy scenario where v2 fails, SSRO v5 (the priority-based variant) maintains the highest consistency (CV: 0.99 in Table~\ref{T:Stats}). This suggests it is the most robust general-purpose synchronization technique across diverse proxy architectures.

\item Impact of buffer-induced jitter: Comparing Table~\ref{T:Stats} and Table~\ref{T:Stats} reveals that NGINX's buffering mechanism acts as a stochastic filter. While buffering is intended for performance, it introduces micro-delays that stochastically disrupt the last-byte synchronization of SPA and SSRO v3, doubling the CV in some cases. Disabling buffers eliminates this jitter, inadvertently smoothing the path for high-precision temporal attacks.

\item Unbuffered mode: A cross-analysis of the three proxies in their unbuffered states reveals distinct reliability profiles. NGINX unbuffered emerges as the most predictable target, maintaining the lowest CV values, making it the preferred choice for an attacker seeking a high-confidence, reproducible exploit. Conversely, HAProxy represents the most extreme environment; while it offers the strongest specific defense by neutralizing SSRO v2 via its default \texttt{QPACK\_MAX\_TABLE\_CAPACITY}, it simultaneously allows for the highest success peaks for other methods, albeit with the worst statistical consistency in terms of CV. Envoy occupies the middle ground; it remains susceptible to the QPACK-based vectors that HAProxy defeats, but its internal scheduling introduces more ``jitter'' and higher relative variance than NGINX, resulting in a less predictable attack surface.

\end{itemize}

This consolidated view serves as empirical evidence that managed synchronization (SSRO) is fundamentally superior to raw protocol racing (SPA) across varying middlebox implementations.

\begin{table*}[!htbp]
\centering
\caption{Consistency ranking (sorted by CV)}
\label{T:Stats}
\resizebox{\linewidth}{!}{
\begin{tabular}{llrrrl}
\hline
\textbf{Proxy / Mode} & \textbf{Attack} & \textbf{Mean} & \textbf{Std. Dev.} & \textbf{CV} & \textbf{Reliability} \\ 
\hline

\multirow{6}{*}{NGINX (buffered)}
& SSRO v2 & 14.78 & 9.50 & 0.64 & Most consistent; most reproducible results. \\
& SSRO v5 & 12.40 & 10.08 & 0.80 & High stability; low relative variation. \\
& SSRO v1 & 13.44 & 12.45 & 0.92 & Moderate consistency. \\
& SPA-H2 & 17.33 & 22.76 & 1.30 & Highly volatile; wide success range. \\
& SPA-H3 & 17.82 & 24.06 & 1.34 & Highly volatile; similar to SPA-H2. \\
& SSRO v3 & 18.58 & 26.40 & 1.41 & Least consistent despite highest mean. \\
\hline

\multirow{6}{*}{NGINX (unbuffered)}
& SSRO v2 & 15.71 & 9.54 & 0.60 & Optimal balance of success and stability. \\
& SSRO v5 & 12.29 & 9.29 & 0.75 & Stable with predictable spread. \\
& SSRO v1 & 13.29 & 11.31 & 0.84 & Moderate reliability. \\
& SSRO v3 & 20.67 & 17.67 & 0.84 & Highest mean but volatile. \\
& SPA-H3 & 18.76 & 16.29 & 0.85 & High mean, large fluctuations. \\
& SPA-H2 & 17.53 & 15.33 & 0.86 & High variance relative to mean. \\
\hline

\multirow{6}{*}{Envoy (unbuffered)}
& SSRO v2 & 20.22 & 14.98 & 0.74 & Highest mean with lowest variation. \\
& SSRO v5 & 16.27 & 13.95 & 0.86 & Stable despite unbuffered mode. \\
& SPA-H3 & 12.04 & 11.84 & 0.98 & Moderate consistency. \\
& SSRO v3 & 17.67 & 18.09 & 1.02 & Volatile but strong performance. \\
& SSRO v1 & 17.84 & 19.57 & 1.10 & Inconsistent outcomes. \\
& SPA-H2 & 18.29 & 25.29 & 1.38 & Least predictable. \\
\hline

\multirow{6}{*}{HAProxy (unbuffered)}
& SSRO v5 & 11.62 & 11.56 & 0.99 & Most consistent (CV < 1.0). \\
& SPA-H3 & 21.04 & 28.94 & 1.38 & High impact but low reliability. \\
& SPA-H2 & 15.71 & 22.32 & 1.42 & Volatile under timing noise. \\
& SSRO v1 & 12.53 & 18.57 & 1.48 & Unreliable relative to others. \\
& SSRO v3 & 21.31 & 32.13 & 1.51 & Most erratic distribution. \\
& SSRO v2 & 0.00 & 0.00 & N/A & Neutralized (QPACK\_MAX\_TABLE\_CAPACITY = 0). \\
\hline

\end{tabular}}
\end{table*}

\end{document}